\documentclass{IEEEtaes}

\usepackage{color,array,amsthm}
\usepackage{graphicx}
\usepackage{etoolbox}

\makeatletter
\patchcmd{\HyOrg@maketitle}{0018-9251\ \copyright\ \@pubyear\ IEEE}{}{}{\errmessage{arXiv patch: copyright line not found}}
\def\arxiv@foot{PREPRINT SUBMITTED TO IEEE TRANSACTIONS ON AEROSPACE AND ELECTRONIC SYSTEMS}
\patchcmd{\ps@headings}{IEEE TRANSACTIONS ON AEROSPACE AND ELECTRONIC SYSTEMS\hspace*{7pt} VOL.\ \@jvol,\ No.\ \@jnum\hspace*{7pt} \@jmonth\ \@pubyear}{\arxiv@foot}{}{\errmessage{arXiv patch: headings footer not found}}
\patchcmd{\ps@plain}{IEEE TRANSACTIONS ON AEROSPACE AND ELECTRONIC SYSTEMS\hspace*{7pt} VOL.\ \@jvol,\ No.\ \@jnum\hspace*{7pt} \@jmonth\ \@pubyear}{\arxiv@foot}{}{\errmessage{arXiv patch: plain footer 1 not found}}
\patchcmd{\ps@plain}{IEEE TRANSACTIONS ON AEROSPACE AND ELECTRONIC SYSTEMS\hspace*{7pt} VOL.\ \@jvol,\ No.\ \@jnum\hspace*{7pt} \@jmonth\ \@pubyear}{\arxiv@foot}{}{\errmessage{arXiv patch: plain footer 2 not found}}
\makeatother
\usepackage{amsmath,amssymb,bm}
\usepackage{booktabs}
\usepackage{cite}

\jvol{XX}
\jnum{XX}
\jmonth{XXXXX}
\paper{1234567}
\pubyear{2026}
\doiinfo{TAES.2026.Doi Number}

\newcommand{\Xset}{\mathcal{X}}          
\newcommand{\Zset}{\mathcal{Z}}          
\newcommand{\pd}{p_{\mathrm{D}}}         
\newcommand{\lfa}{\lambda_{\mathrm{C}}}  
\newcommand{\cno}{C/N$_0$}               

\makeatletter
\def\section{\@startsection{section}{1}{\z@}{12pt \@plus 2pt \@minus 2pt}{4pt}{\sectionfont}}
\def\subsection{\@startsection{subsection}{2}{\z@}{10pt \@plus 2pt \@minus 2pt}{4pt}{\subsectionfont}}
\def\table{\def\@floatboxreset{\reset@font\scriptsize\@setminipage}\@float{table}}
\@namedef{table*}{\def\@floatboxreset{\reset@font\scriptsize\@setminipage}\@dblfloat{table}}
\patchcmd{\thebibliography}{\labelsep11pt}{\labelsep0.5em}{}{}
\patchcmd{\thebibliography}{\advance\leftmargin10\p@\relax}{}{}{}
\patchcmd{\thebibliography}{\itemindent-10\p@}{\itemindent\z@}{}{}
\makeatother

\begin{document}

\title{Crowdsourced Multi-Jammer Tracking in Urban Canyons with Learned Detection and Random Finite Set Filtering}

\author{MARIONA JARAMILLO-CIVILL}
\affil{Northeastern University, Boston, MA 02115, USA}

\author{LUIS GONZ\'ALEZ-GUDI\~NO}
\affil{University of Massachusetts Boston, Boston, MA 02125, USA}

\author{TALES IMBIRIBA}
\affil{University of Massachusetts Boston, Boston, MA 02125, USA}

\author{PAU CLOSAS}
\member{Senior Member, IEEE}
\affil{Northeastern University, Boston, MA 02115, USA}

\receiveddate{This work has been submitted to the IEEE for possible publication. Copyright may be transferred without notice, after which this version may no longer be accessible.\\ This work has been partially supported by the National Science Foundation under Awards 1845833, 2326559 and 2530870.}

\corresp{Corresponding author: M. Jaramillo-Civill.}

\authoraddress{M. Jaramillo-Civill and P. Closas are with the Department of Electrical and Computer Engineering, Northeastern University, Boston, MA 02115 USA (e-mail: \href{mailto:jaramillocivill.m@northeastern.edu}{jaramillocivill.m@northeastern.edu};
\href{mailto:closas@northeastern.edu}{closas@northeastern.edu}). L. Gonz\'alez-Gudi\~no and T. Imbiriba are with the Department of Computer Science, University of Massachusetts Boston, Boston, MA 02125 USA (e-mail: \href{mailto:l.gonzalezgudino001@umb.edu}{l.gonzalezgudino001@umb.edu};
\href{mailto:tales.imbiriba@umb.edu}{tales.imbiriba@umb.edu}).}

\markboth{JARAMILLO-CIVILL ET AL.}{CROWDSOURCED MULTI-JAMMER TRACKING IN URBAN CANYONS}
\maketitle

\begin{abstract}
This paper addresses localization and tracking of an unknown number of moving jammers in urban areas from crowdsourced received signal strength (RSS) measurements, with focus on global navigation satellite system (GNSS) jammers. The problem combines four challenges: superposition of jammer signals at each sensor, signal propagation dominated by street canyons and building shadowing, sparse sensing, and an unknown number of jammers to estimate and associate over time. The proposed track-after-detect system pairs a convolutional detector trained on ray-traced data with a Poisson multi-Bernoulli mixture (PMBM) filter. The former converts each scan of RSS measurements into jammer detections, while the latter produces jammer tracks. Detector and filter interact through a per-detection clutter intensity, learned from the detector confidence or from how well each detection explains the measured RSS field, and both operating points are selected jointly to minimize the generalized optimal subpattern assignment (GOSPA) metric on validation sequences. The proposed method is validated on realistic ray-traced datasets, which show that both detection and GOSPA performance improve compared with the mean-shift multiple-jammer baseline. 
\end{abstract}


\section{INTRODUCTION AND RELATED WORK}
\label{sec:intro}

Jammers are non-cooperative emitters that disrupt radio reception, often moving and switching on and off intermittently. In an attack, the number of jammers is unknown and several may operate at once involving multiple transmitters
\cite{zhan_deepmtl_2021}. Jamming is a known denial-of-service attack in most wireless communication systems, but it has consequential impacts when attacking global navigation satellite system (GNSS) reception \cite{amin_vulnerabilities_2016} as it can affect critical infrastructure and services \cite{ioannides2016known,borio2016impact}. Monitoring jammers with dedicated equipment is costly and requires human supervision \cite{mehr_navigation_2023}, whereas crowdsourced receivers that report their received signal strength (RSS) scale to large areas and localize jammers accurately when enough users participate \cite{khaledi_simultaneous_2017,borio_jammer_2016,jaramillo-civill_jammer_2025,strizic_crowdsourcing_2018,olsson_using_2023}. Since the jammers cannot be identified, their incoherent contributions add up at every sensor \cite{khaledi_simultaneous_2017}, and this superposition, together with the multipath and shadowing caused by buildings, makes locating several jammers in a city challenging \cite{groves2011shadow}.

This work focuses on localization of jamming sources based on received power, with focus on GNSS jammers although not specific to any band \cite{borio_gnss_2012,marata_trends_2026}. The approach leverages that satellite signals arrive below the thermal noise floor \cite{nardin_crowdsourced_2023} and are recovered only through the processing gain, so a jammer that raises the noise floor lowers the effective carrier-to-noise density ratio (\cno) of every satellite \cite{borio_jammer_2016}, potentially preventing GNSS operation even at low power. On the other hand, jammers have a stronger power signature than GNSS satellites, which is utilized for their detection and localization \cite{nardin_crowdsourced_2023,jaramillo-civill_jammer_2025}.
Most crowdsourced GNSS approaches use \cno\ \cite{borio_jammer_2016,liu_gnss_2021,bai_map_2024,chen_localization_2025} or the automatic gain control (AGC) level \cite{strizic_crowdsourcing_2018,olsson_using_2023,yan_gnss_2025}, which depend on the receiver, the satellite geometry and calibration \cite{borio_jammer_2016}. Instead, we use RSS, which depends only on the incident field, adds linearly across jammers and follows from ray tracing in any band.

Prior work has mostly focused on localizing a single jammer. Model-based methods use weighted centroid localization \cite{wang_weighted_2011}, least squares \cite{wei_jammer_2017}, maximum-likelihood estimation under a path-loss (PL) model \cite{nardin_jamming_2023} or multilateration \cite{yang_multilateration_2016}. Hybrid methods add a learned correction to the PL model \cite{nardin_jamming_2023,nardin_crowdsourced_2023,jaramillo-civill_jammer_2025} or, in our earlier work, fuse it with a convolutional neural network (CNN) that reads building-height maps \cite{jaramillo-civill_bayesian_2026}. A purely data-driven method uses a graph neural network with a weighted-centroid prior \cite{herzalla_graph_2025}, and acquisition-aware path planning steers a mobile agent toward informative measurements \cite{gonzalez-gudino_active_2026}. All of these methods localize a single jammer and assume that jamming has already been detected.

A monitoring system, however, must localize an unknown number of jammers from the RSS reported by distributed sensors \cite{liu_gnss_2021,bhamidipati_simultaneous_2018}. An adversary can also defeat any single-jammer localization method by operating multiple transmitters simultaneously \cite{zhan_deepmtl_2021}. Moreover, such methods assume that exactly one jammer is present, or at most test for the presence of one \cite{strizic_crowdsourcing_2018,olsson_using_2023}. Since the number of jammers is unknown, their cardinality must be estimated along with their positions, addressing detection and localization together.

\subsection{Multiple-Jammer Localization}
\label{sec:rw-mtl}

Detecting jammers through the receivers they degrade poses a sensing-centric integrated sensing and communication (ISAC) problem, in which the interference itself becomes the target \cite{marata_trends_2026}. However, localizing multiple jammers in a city is difficult for four reasons:
\begin{enumerate}
\def\labelenumi{\arabic{enumi})}
\item \emph{Superposition.} Each sensor observes the sum of all jammer signals, whose contributions may not be separable \cite{zhan_deepmtl_2021}, so multilateration applies to one jammer only \cite{bhamidipati_simultaneous_2018} and the footprints of nearby jammers merge \cite{bai_map_2024}.
\item \emph{Unknown propagation.} Real jammers do not follow a PL law in urban environments
\cite{yan_gnss_2025,nardin_jamming_2023,nardin_crowdsourced_2023,jaramillo-civill_jammer_2025,gonzalez-gudino_active_2026}, where the field channels along street canyons and suffers heavy attenuation in building shadows \cite{jaramillo-civill_bayesian_2026}.
\item \emph{Uneven sensing.} Crowdsourced sensors are wherever users happen to be, mostly clustered outdoors along streets. Consequently, the field is sampled sparsely and unevenly, and a jammer in a sensor gap may go unheard.
\item \emph{Unknown presence.} There may be no jammer at all, so each local maximum of the field must be judged strong enough and of the right shape to be the peak of a jammer.
\end{enumerate}

In GNSS, approaches to localize multiple jammers have been proposed by a mean shift over the receivers weighted by their jam-to-signal ratio \cite{liu_clustering_2020}, by clustering the receivers whose
\cno\ drops \cite{liu_gnss_2021}, by segmenting a jamming map reconstructed from crowdsourced \cno\ \cite{bai_map_2024}, and by detecting them as objects in rasterized \cno\ maps \cite{chen_localization_2025}. Clustering and segmentation handle superposition poorly and miscount nearby jammers \cite{bai_map_2024}. The last three were evaluated only on path-loss simulations, and the mean shift on ray tracing over terrain without buildings, all with at least one jammer.

Outside GNSS, the same problem, called multiple-transmitter localization (MTL), arises in shared spectrum bands, where unauthorized transmitters must be located. There, DeepMTL \cite{zhan_deepmtl_2021} outperforms SPLOT \cite{khaledi_simultaneous_2017}, MAP$^{*}$ \cite{zhan_efficient_2020} and DeepTxFinder \cite{zubow_deeptxfinder_2020} by 50\% or more in accuracy and runs orders of magnitude faster than the first two. SPLOT assumes a propagation model and is ineffective for nearby transmitters, MAP$^{*}$ depends on per-location training data, and DeepTxFinder trains one CNN per number of transmitters, which caps that number. Designed for low-cost crowdsourced sensors, DeepMTL instead splits localization into two computer-vision problems. A CNN translates the sensor power measurements, arranged as a 2D array, into a map of likely transmitter locations. An object detector then turns the peaks into positions.

Learning this mapping from data suits an unknown propagation field, which makes DeepMTL our starting point, but it was evaluated under milder versions of all four difficulties. Its transmitters radiate 0--5~dBm, in the lower part of the range measured on commercial L-band jammers, which extends beyond one watt
\cite{rh_signal_2011}. Its fields come from log-distance and Longley--Rice models, which ignore most of the three-dimensional structure of a city. Moreover, its sensors are placed at random over the whole area and every sample contains at least one transmitter. Whether DeepMTL-type localization works for strong jammers in cities has therefore not been shown. As experiments with active jammers are legally restricted \cite{marata_trends_2026}, we generate realistic urban datasets with Sionna RT \cite{hoydis_sionna_2023}, which traces the propagation paths through a three-dimensional model of the city
\cite{yun_ray_2015}.

\subsection{From Localization to Jammer Tracking}
\label{sec:rw-tracking}

Interference management comprises detection, classification, localization and mitigation \cite{marata_trends_2026}. Since a jammer may move before it is mitigated, it must be tracked rather than localized once, which adds two difficulties to the four of Section~\ref{sec:intro}-\ref{sec:rw-mtl}.
\begin{enumerate}
\def\labelenumi{\arabic{enumi})}
\setcounter{enumi}{4}
\item \emph{Association over time.} Every scan, i.e., the set of RSS measurements collected at one time instant, brings new position estimates, and each must be assigned to a jammer already being tracked, to a new jammer or to a false alarm, while jammers move and disappear.
\item \emph{Filtering the field directly.} Tracking from the RSS itself, i.e., track-before-detect (TBD), means predicting, at every scan, the RSS of every hypothesized set of jammers at every sensor, which requires the propagation field everywhere and couples all jammers in one likelihood.
\end{enumerate}

Existing trackers sidestep the latter difficulty by assuming a propagation model. In general multi-target tracking, superpositional probability hypothesis density (PHD), cardinalized PHD (CPHD) filters \cite{nannuru_computationally_2013} and TBD filters for nested superpositional measurements \cite{lynch_track-before-detect_2026} take this model as given. The trackers most closely related to our work are a crowdsourced particle filter that finds jammers one at a time \cite{yozevitch_save_2021} and a Gaussian-mixture PHD filter for stationary jammers \cite{bhamidipati_simultaneous_2018}. They both assume line-of-sight free-space PL (the Friis model).

To cope with the unknown urban propagation of multiple jammers, we adopt track-after-detect (TAD) under the point-target model. A detector first reduces each scan to a set of detections and the tracker operates on these detections alone. The point-target model assumes that each target yields, with a given probability, at most one detection per scan, that each detection originates from at most one target, and that the remaining detections are false alarms. Here the detections are jammer positions and any multiple-jammer localizer can serve as the detector. We use a DeepMTL-type detector whose peak suppression yields at most one detection per jammer. Association across scans then reduces to the standard data-association problem and the tracker requires only a detection probability and a clutter model. We model the jammers as a random finite set (RFS) because their number is unknown. Among RFS filters, we adopt the Poisson multi-Bernoulli mixture (PMBM) filter, which is conjugate for the point-target model \cite{garcia-fernandez_poisson_2018}. Its Poisson component represents jammers that exist but have not yet been detected, such as those in sensor gaps.

RFS filters have also been used to track a radar target under deception jamming by absorbing the jammer-induced returns into the clutter model
\cite{calatrava_random_2025}. Instead of fixing the clutter model by hand or estimating it online \cite{mahler_cphd_2011}, we shape it per detection, with the detector's confidence or with a fit of the detection to the RSS field, and select the operating point by the multi-object error of the complete system on validation sequences.

Although designed for simpler propagation, some of the methods reviewed above can run on our data and serve as baselines (Sections~\ref{sec:experiments}-\ref{sec:exp-det-baselines} and~\ref{sec:experiments}-\ref{sec:exp-track}). For localization, the multiple-jammer mean-shift method of \cite{liu_clustering_2020} serves as our baseline, since the localizers of \cite{borio_jammer_2016,wang_efficient_2020} handle a single jammer. For tracking, we also feed its detections to our tracker, isolating what the detector contributes.

\subsection{Contributions}
\label{sec:contributions}

To our knowledge, no prior system detects, localizes and tracks an unknown and possibly zero number of moving jammers from crowdsourced RSS under urban propagation. Our main contributions are as follows.
\begin{enumerate}
\def\labelenumi{\arabic{enumi})}
\item \emph{Detection and localization of multiple jammers.} A DeepMTL-type detector, adapted to strong jammers in a city by enlarging its area and adding a sensor mask to its input, resolves the superposition of jammer signals under unknown propagation, uneven sensing and unknown presence.
\item \emph{Tracking of multiple jammers.} Through track-after-detect, a PMBM filter associates detections over time, lowering misses and false alarms. We interface the detector and the tracker through a per-detection likelihood ratio, either from the detector confidence or from how well the detection explains the measured RSS under the city's propagation, which scales its clutter intensity and further lowers tracking error.
\item \emph{Urban ray-traced datasets.} We generate ray-traced snapshot and trajectory datasets of Midtown Manhattan and use them to show that the detection stage governs the tracking error.
\end{enumerate}

We deliberately study a single highly urban layout, Midtown Manhattan, whose skyscrapers make the field strongly layout dependent, to establish whether the inverse of an urban propagation field for a given city can be learned and tracked through. The detector is trained for the city, the L1 band and a fixed jammer power, so we compare with existing methods by running them on our data (Sections~\ref{sec:experiments}-\ref{sec:exp-det-baselines} and~\ref{sec:experiments}-\ref{sec:exp-track}) and leave generalization to other cities, bands, powers and a time-varying number of jammers for future work.

In the remainder of the paper, Section~\ref{sec:formulation} formulates the problem, Section~\ref{sec:tad} presents the detector and the PMBM tracker with per-detection clutter, Section~\ref{sec:datasets} the datasets, Section~\ref{sec:experiments} the experiments, and Section~\ref{sec:discussion} concludes.

\section{PROBLEM FORMULATION}
\label{sec:formulation}

Let $\mathcal{A}\subset\mathbb{R}^2$ be the monitored urban area and $\mathcal{A}_{\mathrm{o}}\subset\mathcal{A}$ its outdoor part, i.e., the area not covered by buildings. At scan times $t = 0, 1, \dots$, an unknown number $K_t\ge0$ of jammers, possibly none, is active at positions $\mathbf{p}_{t,1},\dots,\mathbf{p}_{t,K_t}\in\mathcal{A}_{\mathrm{o}}$. They are observed by $N_t$ crowdsourced receivers at known positions $\mathbf{s}_{t,1},\dots,\mathbf{s}_{t,N_t}\in\mathcal{A}_{\mathrm{o}}$. Because the jammers transmit mutually uncorrelated signals, their received powers add linearly. At scan $t$, sensor $n$ reports the RSS in dBW as
\begin{equation} y_{t,n} = 10\log_{10}\!\Big(P_{\mathrm{N}} + \sum_{k=1}^{K_t} h(\mathbf{s}_{t,n},\mathbf{p}_{t,k})\Big) + \varepsilon_{t,n},
\label{eq:rss}
\end{equation}
where $h(\mathbf{s},\mathbf{p})$ is the power, in watts, received at $\mathbf{s}$ from a jammer at $\mathbf{p}$; $P_{\mathrm{N}}$ is the noise power in the receiver band; and $\varepsilon_{t,n}\sim\mathcal{N}(0,\sigma_\varepsilon^2)$ models independent measurement errors in dB. In a city, $h(\cdot,\cdot)$ is shaped by reflection, diffraction and blockage by buildings, it admits no closed form, and is unknown.

The multi-jammer state at scan $t$ is the RFS
\begin{equation}
\Xset_t = \{\mathbf{x}_{t,1},\dots,\mathbf{x}_{t,K_t}\}, \qquad
\mathbf{x}_{t,k} = [\mathbf{p}_{t,k}^{\top},\ \dot{\mathbf{p}}_{t,k}^{\top}]^{\top},
\label{eq:state}
\end{equation}
of positions and velocities. The objective is to estimate $\Xset_t$ at every scan from the scans $\mathbf{y}_{0:t}$, with $\mathbf{y}_t = \{\mathbf{s}_{t,n}, y_{t,n}\}_{n=1}^{N_t}$, and the error is measured by the generalized optimal subpattern assignment (GOSPA) metric \eqref{eq:gospa}.

Estimating $\Xset_t$ directly from $\mathbf{y}_t$, i.e., by TBD, requires knowing the likelihood $l(\mathbf{y}_t\,|\,\Xset_t)$
\cite{nannuru_computationally_2013,lynch_track-before-detect_2026}. This likelihood depends on the unknown $h$ and couples all jammers, so it does not factorize over measurements, the property on which the data association of the PMBM filter rests \cite{garcia-fernandez_poisson_2018}. We therefore decompose the problem into two stages by TAD. A detector $D$ maps each scan to a finite set of $M_t$ position measurements,
\begin{equation}
\Zset_t = D(\mathbf{y}_t) = \{\mathbf{z}_{t,1},\dots,\mathbf{z}_{t,M_t}\}\subset\mathcal{A},
\label{eq:tad}
\end{equation}
and a tracker estimates $\Xset_t$ from $\Zset_{0:t}$ under the standard point-target model \cite{garcia-fernandez_poisson_2018}. In this model, each jammer $\mathbf{x}$ is detected with probability $\pd$, generating a single measurement $\mathbf{z}\in\mathcal{A}$ with density $p(\mathbf{z}\,|\,\mathbf{x})$, and each measurement originates from at most one jammer. The remaining detections are clutter, modeled as an independent Poisson RFS with intensity $\lfa(\mathbf{z})$.
Section~\ref{sec:tad} presents the detector, the tracker and how they interface (Fig.~\ref{fig:pipeline}).

\section{METHODOLOGY: TRACK-AFTER-DETECT}
\label{sec:tad} 
\begin{figure*}[t]
\centering
\includegraphics[width=\textwidth]{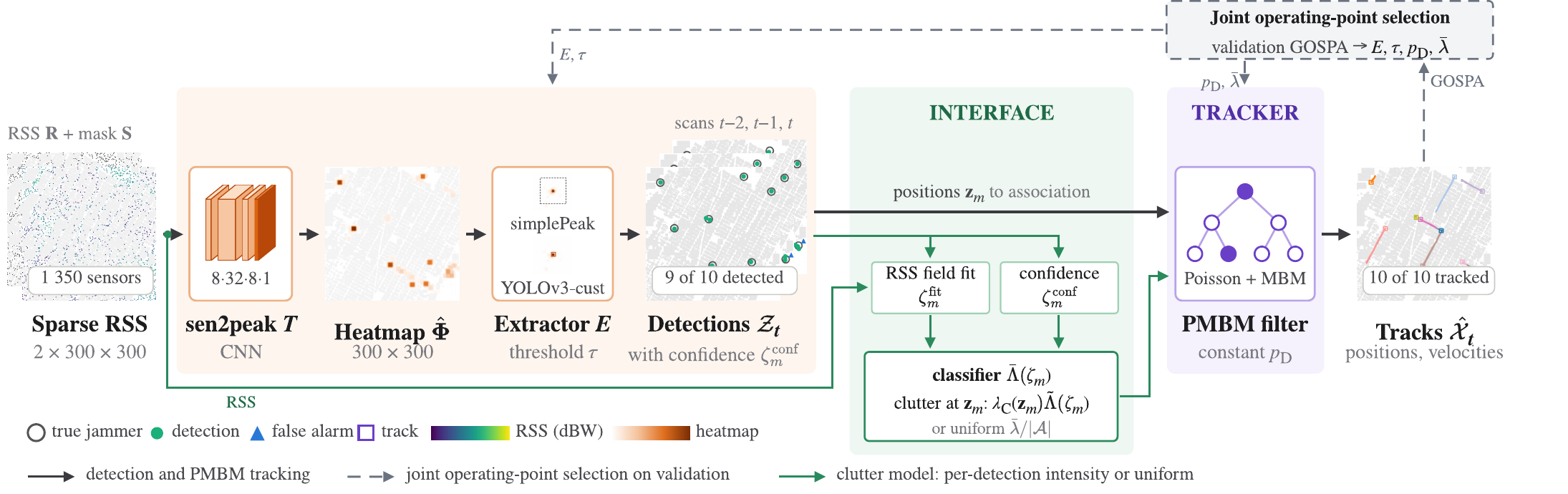}
\caption{Track-after-detect on the last scan of a test scenario with $K=10$ jammers at $\eta=1.5\%$. The detections enter the PMBM filter, and their score, $\zeta_m^{\mathrm{conf}}$ or $\zeta_m^{\mathrm{fit}}$, sets the clutter intensity of each. The joint operating-point selection sets $E$, $\tau$, $\pd$ and $\bar\lambda$ by validation GOSPA.}
\label{fig:pipeline}
\end{figure*}

The method has two stages (Fig.~\ref{fig:pipeline}): a learned detector reduces each scan to potential jammer positions (Section~\ref{sec:tad}-\ref{sec:detector}), and a PMBM filter tracks them over time, with uniform or per-detection clutter (Section~\ref{sec:tad}-\ref{sec:rfs}).

\subsection{Learned Multiple-Jammer Detector}
\label{sec:detector}

\emph{Two-stage design.} The detector adapts DeepMTL \cite{zhan_deepmtl_2021}, to which we refer for details. It factors $D = E\circ T$ into two stages, in which sen2peak ($T$) translates the sensor readings, arranged as an image, into a heatmap whose peaks mark likely jammer positions, and an extractor ($E$) turns these peaks into positions. Each stage solves a simpler problem than the whole detector, and since both operate on images, both can exploit spatial structure with convolutional neural networks. Our changes follow from three differences with the original setting. First, our jammers radiate far more power than its transmitters. A stronger jammer is heard farther, so our scenes cover a larger area to leave room for more jammers. Second, our fields are ray traced through buildings and computed on a plane at the height of the jammers. This plane lies outdoors only in the streets, so our sensors are confined to them. The original setting instead places sensors anywhere and uses log-distance and terrain models that ignore buildings and the urban layout. Our sensing is therefore uneven, and the field depends on the layout of the city. Third, our scenes may contain no jammer, a case absent from the original data.

\subsubsection{Stage 1: sen2peak}

\emph{Observation grid.} Each scan is mapped onto a $G\times G$ grid of square cells covering $\mathcal{A}$. We retain the original cell resolution but increase $G$ to span the larger area. The set $\mathcal{S}\subset\{1,\dots,G\}^2$ indexes the cells containing a receiver, with at most one receiver per cell.

\emph{Input image.} With the noise floor $\bar P_{\mathrm{N}} = 10\log_{10}P_{\mathrm{N}}$ in dBW, let $y_{uv}$ be the RSS in cell $(u,v)$ if $(u,v)\in\mathcal{S}$ and $\bar P_{\mathrm{N}}$ otherwise. The input of sen2peak is the pair of images $(\mathbf{R},\mathbf{S})$, with
\begin{equation} R_{uv} = \frac{\max(y_{uv},\bar P_{\mathrm{N}})-\bar P_{\mathrm{N}}}{|\bar P_{\mathrm{N}}|/2}
\label{eq:input}
\end{equation}
and $S_{uv} = 1$ if $(u,v)\in\mathcal{S}$ and 0 otherwise. Equation \eqref{eq:input} is the original normalization, to which we add the clipping at the noise floor, which keeps noise-only readings from turning negative, and the mask, which distinguishes a sensor that hears only noise from an empty cell.

\emph{Target image.} The target $\mathbf{\Phi}$ places a Gaussian blob of amplitude $A$ and width $\sigma_{\mathrm{b}}$ on a square window $\Omega_k$ of cells centered on each jammer $k$,
\begin{equation}
\Phi_{uv} = \max_{k\,:\,(u,v)\in\Omega_k} A\exp\!\big(-\|\mathbf{q}_{uv}-\mathbf{p}_k\|^2/(2\sigma_{\mathrm{b}}^2)\big),
\label{eq:target}
\end{equation}
where $\mathbf{q}_{uv}$ is the center of cell $(u,v)$, and $\Phi_{uv} = 0$ outside every window. A large $A$ keeps the few jammer cells from being outweighed by the background in the loss.

\emph{Architecture.} The sen2peak network is the original stack of convolutions with ReLU activations, so each output cell depends only on the input cells within its receptive field. We remove its group normalization, which would rescale a jammer-free scan to the level of a full one.

\emph{Training objective.} The sen2peak network is trained to minimize the mean squared error between its output $T(\mathbf{R},\mathbf{S})$ and the target,
\begin{equation}
\mathcal{L} = \frac{1}{G^2}\sum_{u,v=1}^{G}\big([T(\mathbf{R},\mathbf{S})]_{uv}-\Phi_{uv}\big)^2
\label{eq:mse}
\end{equation}
keeping the checkpoint with the lowest validation loss.

\subsubsection{Stage 2: Peak Extraction}
\label{sec:extraction}

The extractor $E$ maps the heatmap $\hat{\mathbf{\Phi}} = T(\mathbf{R},\mathbf{S})$ to the measurement set $\Zset_t$ of \eqref{eq:tad}. We compare the two extractors of DeepMTL.

\emph{simplePeak.} This rule, which has no trained parameters, declares cell $(u,v)$ a peak if
\begin{equation}
\hat\Phi_{uv} > \tau \quad\text{and}\quad
\hat\Phi_{uv} = \max_{|u'-u|\le\rho,\ |v'-v|\le\rho}\hat\Phi_{u'v'},
\label{eq:peak}
\end{equation}
that is, if its value exceeds the threshold $\tau$ and is the largest in the $(2\rho+1)\times(2\rho+1)$ window of cells centered on it, so that a weaker maximum within the suppression radius $\rho$ of a stronger one is suppressed. The position of each peak is refined by the value-weighted centroid of the cell and its four neighbors.

\emph{YOLOv3-cust.} This adaptation of YOLOv3
\cite{redmon_yolov3_2018} predicts, for each anchor box $a$, a box $\hat{\mathbf{b}}_a$, whose center $\hat{\mathbf{z}}_a$ is the position estimate, and an objectness $\hat o_a\in(0,1)$, the probability that it holds a jammer. Each target box $\mathbf{b}_a$ is a square as wide as a blob and centered on a jammer. The network is trained with
\begin{equation}
\begin{split}
\mathcal{L}_{\mathrm{Y}} = {}&\frac{1}{|\mathcal{B}^{+}|}\sum_{a\in\mathcal{B}^{+}}
\Big(\|\hat{\mathbf{b}}_a-\mathbf{b}_a\|^2-\log\hat o_a\Big)\\ &-\frac{\omega}{|\mathcal{B}^{-}|}\sum_{a\in\mathcal{B}^{-}}\log(1-\hat o_a),
\end{split}
\label{eq:yolo}
\end{equation}
where $\mathcal{B}^{+}$ holds the anchor that best matches each true jammer, $\mathcal{B}^{-}$ the anchors whose intersection over union (IoU) with every true jammer is under 0.5, and $\omega$ weights these empty boxes. At inference, the boxes with $\hat o_a > \tau_{\mathrm{o}}$ are kept, and non-maximum suppression removes each box that overlaps one of higher objectness with IoU over $\theta_{\mathrm{NMS}}$. The centers $\hat{\mathbf{z}}_a$ of the remaining boxes form $\Zset_t$.

Besides the peaks coming from jammers, the heatmap has small spurious peaks. simplePeak keeps only the highest value in each window, so it needs a wide window to discard these peaks, and this window also discards a jammer close to a stronger one. YOLOv3-cust instead learns to tell spurious peaks from jammers, so it keeps two jammers apart unless their blobs overlap. Each extractor has its own advantage: simplePeak needs no training, and YOLOv3-cust separates close jammers.

\emph{Operating point.} The threshold of each extractor, $\tau$ or $\tau_{\mathrm{o}}$, trades misses for false alarms and is selected in Section~\ref{sec:experiments}-\ref{sec:exp-track}, together with the tracker's parameters.

\subsection{Random Finite Set Model and PMBM Tracker}
\label{sec:rfs}

\subsubsection{Dynamic and Measurement Models}
\label{sec:models}

The state $\mathbf{x} = [\mathbf{p}^{\top},\dot{\mathbf{p}}^{\top}]^{\top}$ of a jammer is assumed in nearly constant-velocity with linear/Gaussian transition
\begin{equation}
\begin{split} &g(\mathbf{x}\,|\,\mathbf{x}') = \mathcal{N}(\mathbf{x};\mathbf{F}\mathbf{x}',\mathbf{Q}),\quad
\mathbf{F} = \begin{bmatrix}\mathbf{I}_2 & \Delta\,\mathbf{I}_2\\ \mathbf{0}_2 & \mathbf{I}_2\end{bmatrix},\\ &\mathbf{Q} = \sigma_q^2\begin{bmatrix}\tfrac{\Delta^4}{4}\mathbf{I}_2 & \tfrac{\Delta^3}{2}\mathbf{I}_2\\[2pt]
\tfrac{\Delta^3}{2}\mathbf{I}_2 & \Delta^2\,\mathbf{I}_2\end{bmatrix},
\end{split}
\label{eq:cv}
\end{equation}
where $\Delta$ is the scan period, $\sigma_q$ is the standard deviation of the white acceleration noise, and $\mathbf{I}_2$ and $\mathbf{0}_2$ are the $2\times 2$ identity and zero matrices. Between scans, each object survives with probability $p_{\mathrm{S}}$ independently of the others, and new objects appear as a Poisson RFS with intensity $\lambda_{\mathrm{B}}(\mathbf{x})$, independent of the surviving ones. The measurements follow the point-target model of Section~\ref{sec:formulation} \cite[Sec.~II]{garcia-fernandez_poisson_2018} with the linear/Gaussian density
\begin{equation} p(\mathbf{z}\,|\,\mathbf{x}) = \mathcal{N}(\mathbf{z};\mathbf{H}\mathbf{x},\mathbf{R}),\quad
\mathbf{H} = [\mathbf{I}_2\ \ \mathbf{0}_2],\quad \mathbf{R} = \sigma_r^2\mathbf{I}_2 .
\label{eq:meas}
\end{equation}
The clutter intensity $\lfa(\mathbf{z})$ is specified in Section~\ref{sec:tad}-\ref{sec:rfs}\ref{sec:interface}.

\subsubsection{PMBM Filter}
\label{sec:pmbm}
We review the PMBM filter \cite{williams_marginal_2015,garcia-fernandez_poisson_2018}, which handles an unknown number of jammers through three parts: a Poisson RFS $\mathcal{Y}$ of the jammers not yet detected, Bernoulli RFSs $\mathcal{W}_1,\dots,\mathcal{W}_{n_{\mathrm{b}}}$ of the $n_{\mathrm{b}}$ potentially detected jammers, one per measurement received so far, and a mixture over global hypotheses for the unknown associations between measurements and jammers. With intensity $\mu(\mathbf{x})$, $\mathcal{Y}$ has density \cite[eq.~(8)]{garcia-fernandez_poisson_2018}
\begin{equation}
f^{\mathrm{p}}(\mathcal{Y}) = e^{-\int\mu(\mathbf{x})\,d\mathbf{x}}\prod_{\mathbf{x}\in\mathcal{Y}}\mu(\mathbf{x}),
\label{eq:poisson}
\end{equation}
and, under global hypothesis $j$, with existence probability $r_{j,i}$ and state density $p_{j,i}(\mathbf{x})$, $\mathcal{W}_i$ has density \cite[eq.~(10)]{garcia-fernandez_poisson_2018}
\begin{equation}
f_{j,i}(\mathcal{W}_i) =
\begin{cases}
1-r_{j,i}, & \mathcal{W}_i=\emptyset,\\
r_{j,i}\,p_{j,i}(\mathbf{x}), & \mathcal{W}_i=\{\mathbf{x}\},\\
0, & \text{otherwise}.
\end{cases}
\label{eq:bernoulli}
\end{equation}
The PMBM density is \cite[eqs.~(7), (9), (12)]{garcia-fernandez_poisson_2018}
\begin{equation}
\begin{split}
f(\Xset) &= \sum_{\mathcal{Y}\uplus\mathcal{W}=\Xset} f^{\mathrm{p}}(\mathcal{Y})\,f^{\mathrm{mbm}}(\mathcal{W}),\\
f^{\mathrm{mbm}}(\mathcal{W}) &= \sum_{j} w_j \sum_{\mathcal{W}_1\uplus\dots\uplus\mathcal{W}_{n_{\mathrm{b}}}=\mathcal{W}}\ \prod_{i=1}^{n_{\mathrm{b}}} f_{j,i}(\mathcal{W}_i),
\end{split}
\label{eq:pmbm}
\end{equation}
where $\mathcal{W}=\mathcal{W}_1\uplus\dots\uplus\mathcal{W}_{n_{\mathrm{b}}}$ and $\uplus$ denotes the union of disjoint sets. Each global hypothesis $j$ assigns to every jammer $i$ one local hypothesis, a history of measurements with weight $w_{j,i}$ and density $f_{j,i}$. Every measurement belongs to exactly one of these histories, and the global hypothesis has weight $w_j\propto\prod_i w_{j,i}$, with $\sum_j w_j=1$ \cite[Secs.~III-A, V-A]{garcia-fernandez_poisson_2018}.

The point-target model results in the likelihood of $\Zset$ given $\Xset=\{\mathbf{x}_1,\dots,\mathbf{x}_K\}$ \cite[eqs.~(5)--(6)]{garcia-fernandez_poisson_2018}
\begin{align}
\nonumber l(\Zset\,|\,\Xset) &= e^{-\bar\lambda}\!\!\sum_{\Zset^{\mathrm{c}}\uplus\Zset_1\uplus\dots\uplus\Zset_K=\Zset}\ \prod_{\mathbf{z}\in\Zset^{\mathrm{c}}}\lfa(\mathbf{z})\prod_{i=1}^{K}\hat l(\Zset_i\,|\,\mathbf{x}_i),\\
\hat l(\Zset\,|\,\mathbf{x}) &= \begin{cases} \pd\,p(\mathbf{z}\,|\,\mathbf{x}), & \Zset=\{\mathbf{z}\},\\ 1-\pd, & \Zset=\emptyset,\\ 0, & |\Zset|>1. \end{cases}
\label{eq:lik}
\end{align}
Each term of the sum assigns every measurement either to the clutter $\Zset^{\mathrm{c}}$ or to one jammer, at most one measurement per jammer. The clutter is Poisson with intensity $\lfa(\mathbf{z})$, and $\bar\lambda=\int\lfa(\mathbf{z})\,d\mathbf{z}$ is its mean number of measurements. Jammer $i$ is missed with probability $1-\pd$, and otherwise yields a measurement with density $p(\mathbf{z}\,|\,\mathbf{x}_i)$.

The PMBM density is conjugate for both steps: its prediction under the standard dynamic model of Markov transition, survival with probability $p_{\mathrm{S}}$ and independent Poisson birth, and its update under \eqref{eq:lik}, are again PMBM densities \cite{williams_marginal_2015}, \cite[Secs.~III-C, III-D]{garcia-fernandez_poisson_2018}. 

\emph{Prediction and update.} The prediction from scan $t-1$ to scan $t$ keeps the weights $w_{j,i}$ and is \cite[Sec.~III-D]{garcia-fernandez_poisson_2018}
\begin{align}
\mu(\mathbf{x}) &\leftarrow \lambda_{\mathrm{B}}(\mathbf{x}) + p_{\mathrm{S}}\!\int g(\mathbf{x}\,|\,\mathbf{x}')\,\mu(\mathbf{x}')\,d\mathbf{x}', \label{eq:pred} \\
\nonumber p_{j,i}(\mathbf{x}) &\leftarrow \int g(\mathbf{x}\,|\,\mathbf{x}')\,p_{j,i}(\mathbf{x}')\,d\mathbf{x}',\qquad r_{j,i}\leftarrow p_{\mathrm{S}}\,r_{j,i}.
\end{align}
The update with $\Zset_t$ multiplies $\mu(\mathbf{x})$ by $1-\pd$ and creates for each $\mathbf{z}\in\Zset_t$ a new Bernoulli for $\mathbf{z}$ not associated with a prior jammer, with weight $w(\mathbf{z})$ \cite[Sec.~III-B]{garcia-fernandez_poisson_2018}: $\mathbf{z}$ is then a new track, the first detection of an undetected jammer, with probability $r(\mathbf{z})$ and state density $p_{\mathbf{z}}(\mathbf{x})$, or clutter, with probability $1-r(\mathbf{z})$, in which case the Bernoulli contains no jammer, where
\begin{align}
\label{eq:upd-new} w(\mathbf{z}) &= e(\mathbf{z})+\lfa(\mathbf{z}),\qquad r(\mathbf{z}) = \frac{e(\mathbf{z})}{e(\mathbf{z})+\lfa(\mathbf{z})},\\
\nonumber p_{\mathbf{z}}(\mathbf{x}) &\propto p(\mathbf{z}\,|\,\mathbf{x})\,\mu(\mathbf{x}),\qquad e(\mathbf{z}) = \pd\!\int p(\mathbf{z}\,|\,\mathbf{x})\,\mu(\mathbf{x})\,d\mathbf{x}.
\end{align}
Each local hypothesis $(j,i)$ of a prior jammer yields a hypothesis $\emptyset$, in which the jammer is missed, and a hypothesis $\mathbf{z}$ for each $\mathbf{z}\in\Zset_t$, in which it generates $\mathbf{z}$, with weights $w_{j,i}^{\emptyset}$ and $w_{j,i}^{\mathbf{z}}$, existence probabilities $r_{j,i}^{\emptyset}$ and $r_{j,i}^{\mathbf{z}}$, and density $p_{j,i}^{\mathbf{z}}$ \cite[eqs.~(28)--(31)]{garcia-fernandez_poisson_2018},
\begin{equation}
\begin{split}
w_{j,i}^{\emptyset} &= w_{j,i}(1-r_{j,i}\pd),\ \ r_{j,i}^{\emptyset} = \tfrac{r_{j,i}(1-\pd)}{1-r_{j,i}\pd},\\
w_{j,i}^{\mathbf{z}} &= w_{j,i}\,r_{j,i}\,\pd\!\int p(\mathbf{z}\,|\,\mathbf{x})\,p_{j,i}(\mathbf{x})\,d\mathbf{x},\\
r_{j,i}^{\mathbf{z}} &= 1,\qquad p_{j,i}^{\mathbf{z}}(\mathbf{x}) \propto p(\mathbf{z}\,|\,\mathbf{x})\,p_{j,i}(\mathbf{x}).
\end{split}
\label{eq:upd-old}
\end{equation}
Each updated global hypothesis takes, for every jammer of a prior global hypothesis $j$, either its hypothesis $\emptyset$ or its hypothesis $\mathbf{z}$ for one $\mathbf{z}\in\Zset_t$, with different jammers taking different $\mathbf{z}$. Every $\mathbf{z}$ not taken by a jammer is assigned to its new Bernoulli, with existence probability $r(\mathbf{z})$. The weight of the updated global hypothesis is proportional to the product of its local weights \cite[Sec.~III-C]{garcia-fernandez_poisson_2018}.

With the linear/Gaussian models of Section~\ref{sec:tad}-\ref{sec:rfs}\ref{sec:models} and constant $\pd$, the PMBM recursion stays within Gaussian mixtures \cite[Sec.~V]{garcia-fernandez_poisson_2018} for $\lambda_{\mathrm{B}}$, $\mu$ and each $p_{j,i}$, which are propagated in closed form via per-component Kalman steps. The filter thus weighs a set of association hypotheses instead of committing to one association per scan. As the number of global hypotheses grows combinatorially with the number of measurements, we limit it by ellipsoidal gating, Murty's algorithm and pruning, and approximate the density of each new Bernoulli by one Gaussian, so that each $p_{j,i}$ is Gaussian.

\subsubsection{Per-Detection Clutter Intensity}
\label{sec:interface}
Besides its position, each detection $\mathbf{z}_m$ has a score that indicates whether it is a jammer. We consider the detector confidence $\zeta_m^{\mathrm{conf}}$, such as the objectness of its YOLOv3-cust box, and the RSS field fit $\zeta_m^{\mathrm{fit}}$, which measures how well a jammer at $\mathbf{z}_m$ explains the RSS of the nearby sensors, both defined in Section~\ref{sec:experiments}-\ref{sec:exp-track}. A uniform clutter intensity $\lfa$ ignores this evidence and treats every detection alike. To leverage that information, we augment the measurements of scan $t$ with the scored detections $\tilde{\mathbf{z}}_m=(\mathbf{z}_m,\zeta_m)$, $m=1,\dots,M_t$, with $\zeta_m\in\mathbb{R}$ the score of $\mathbf{z}_m\in\Zset_t$, either $\zeta_m^{\mathrm{conf}}$ or $\zeta_m^{\mathrm{fit}}$, as each tracker uses one of them; they form the set $\tilde{\Zset}_t$. We assume that the scores of scan $t$ are independent of each other and of earlier scans given $\Xset_t$, $\Zset_t$ and the association of the detections with the jammers and the clutter. We also assume that the score of a jammer detection at $\mathbf{z}$ has density $\psi_{\mathrm{J}}(\zeta\,|\,\mathbf{z})$, which depends on the jammer's state only through $\mathbf{z}$, and that of a clutter detection at $\mathbf{z}$ has density $\psi_{\mathrm{C}}(\zeta\,|\,\mathbf{z})$, with $\psi_{\mathrm{J}}>0$ wherever $\psi_{\mathrm{C}}>0$. We show below that, under these assumptions, the scored detections $\tilde{\mathbf{z}}_m$ follow the point-target model, as the detections $\mathbf{z}_m$ do. As in \cite{clark_bayesian_2010}, $\pd$, $\lfa$, $\psi_{\mathrm{J}}$ and $\psi_{\mathrm{C}}$ describe only the detections above the extractor's threshold.

A marking of a point process attaches a random mark to each point \cite[Def.~5.3]{last_lectures_2017}. The marks are drawn independently of each other from a distribution that may depend on its point. In the proposed method, the scores of the clutter detections are such marks, with density $\psi_{\mathrm{C}}(\zeta\,|\,\mathbf{z}_m)$ for the detection at $\mathbf{z}_m$. The marking theorem \cite[Thm.~5.6]{last_lectures_2017} states that a marking of a Poisson RFS is again a Poisson RFS, here on $\mathcal{A}\times\mathbb{R}$. Its intensity is that of the points times the mark density:
\begin{equation}
\tilde\lambda_{\mathrm{C}}(\mathbf{z},\zeta) = \lfa(\mathbf{z})\,\psi_{\mathrm{C}}(\zeta\,|\,\mathbf{z}).
\label{eq:marks}
\end{equation}
Since $\int\psi_{\mathrm{C}}(\zeta\,|\,\mathbf{z})\,d\zeta=1$ for every $\mathbf{z}$, integrating $\tilde\lambda_{\mathrm{C}}$ over $\mathbf{z}$ and $\zeta$ gives $\int\lfa(\mathbf{z})\,d\mathbf{z}=\bar\lambda$, so the expected number of clutter detections is unchanged.
Therefore, the scored detection of a jammer $\mathbf{x}$ has density
\begin{equation}
\tilde p(\mathbf{z},\zeta\,|\,\mathbf{x}) = p(\mathbf{z}\,|\,\mathbf{x})\,\psi_{\mathrm{J}}(\zeta\,|\,\mathbf{z}).
\label{eq:jammer-score}
\end{equation}

The scores change the filter only through the clutter intensity at each detection. From \eqref{eq:marks} and \eqref{eq:jammer-score}, the scored detections follow the point-target model, so their likelihood is \eqref{eq:lik} with $\tilde\lambda_{\mathrm{C}}$ and $\tilde p$, and the PMBM remains conjugate. Its sum runs over the same assignments as for the detections $\Zset$ alone, since each $\tilde{\mathbf{z}}_m$ carries its $\mathbf{z}_m$, and its exponent is still $-\bar\lambda$, as shown after \eqref{eq:marks}. Let $\Lambda(\mathbf{z},\zeta)=\psi_{\mathrm{C}}(\zeta\,|\,\mathbf{z})/\psi_{\mathrm{J}}(\zeta\,|\,\mathbf{z})$ be the likelihood ratio of clutter against jammer, finite since $\psi_{\mathrm{J}}>0$ wherever $\psi_{\mathrm{C}}>0$, and define the per-detection clutter intensity
\begin{equation}
\lambda_{\mathrm{C},m} = \lfa(\mathbf{z}_m)\,\Lambda(\mathbf{z}_m,\zeta_m).
\label{eq:clutter-score}
\end{equation}
In each term of \eqref{eq:lik}, detection $m$ then contributes,
\begin{equation*}
\begin{split}
&\tilde\lambda_{\mathrm{C}}(\mathbf{z}_m,\zeta_m) = \lambda_{\mathrm{C},m}\,\psi_{\mathrm{J}}(\zeta_m\,|\,\mathbf{z}_m),\\
&\pd\,\tilde p(\mathbf{z}_m,\zeta_m\,|\,\mathbf{x}_i) = \pd\,p(\mathbf{z}_m\,|\,\mathbf{x}_i)\,\psi_{\mathrm{J}}(\zeta_m\,|\,\mathbf{z}_m),
\end{split}
\end{equation*}
and a missed jammer contributes $1-\pd$, which contains no score. Every detection is either clutter or a detection of exactly one jammer, so each term contains $\psi_{\mathrm{J}}(\zeta_m\,|\,\mathbf{z}_m)$ exactly once for every $m$. This product is therefore the same in every term and comes out of the sum:
\begin{align}
\label{eq:prop1} l(\tilde{\Zset}\,|\,\Xset) = \Big[\prod_{m=1}^{M_t}\psi_{\mathrm{J}}(\zeta_m\,|\,\mathbf{z}_m)\Big]\, e^{-\bar\lambda}\!\!\sum_{\Zset^{\mathrm{c}}\uplus\Zset_1\uplus\dots\uplus\Zset_K=\Zset}&\\
\nonumber \prod_{\mathbf{z}_m\in\Zset^{\mathrm{c}}}\lambda_{\mathrm{C},m}\prod_{i=1}^{K}\hat l(\Zset_i\,|\,\mathbf{x}_i)&.
\end{align}

As a function of $\Xset$, \eqref{eq:prop1} results from \eqref{eq:lik} with each $\lfa(\mathbf{z}_m)$ replaced by $\lambda_{\mathrm{C},m}$, times a factor that does not depend on $\Xset$. The update normalizes away such a factor, such that the equations of Section~\ref{sec:tad}-\ref{sec:rfs}\ref{sec:pmbm} hold with $\lambda_{\mathrm{C},m}$. There, the clutter intensity appears only in \eqref{eq:upd-new}, becoming
\begin{equation}
w(\mathbf{z}_m) = e(\mathbf{z}_m)+\lambda_{\mathrm{C},m},\quad r(\mathbf{z}_m) = \frac{e(\mathbf{z}_m)}{e(\mathbf{z}_m)+\lambda_{\mathrm{C},m}},
\label{eq:upd-score}
\end{equation}
and the rest of the update is unchanged. A ratio $\Lambda(\mathbf{z}_m,\zeta_m)<1$ lowers $\lambda_{\mathrm{C},m}$, which raises $r(\mathbf{z}_m)$, the probability that $\mathbf{z}_m$ starts a new track, and lowers $w(\mathbf{z}_m)$, which favors the global hypotheses that assign $\mathbf{z}_m$ to a prior jammer; $\Lambda(\mathbf{z}_m,\zeta_m)>1$ does the opposite. As $\Lambda(\mathbf{z}_m,\zeta_m)$ only rescales $\lfa(\mathbf{z}_m)$, the linear/Gaussian implementation is unchanged.

We estimate $\Lambda$ with a classifier trained on labeled detections, instead of $\psi_{\mathrm{J}}$ and $\psi_{\mathrm{C}}$ separately. In \cite{clark_bayesian_2010}, the amplitude densities follow from a signal model with an unknown signal-to-noise ratio, whereas our scores have no tractable generative model, and a ratio of two density estimates is inaccurate where either density is small. The classifier is fitted on a pool of validation detections at the selected threshold, each labeled $d=1$ if the one-to-one matching of Section~\ref{sec:experiments}-\ref{sec:exp-metrics} pairs it with a true jammer and $d=0$ otherwise. A logistic regression $\pi(\zeta)=\big(1+e^{-a_0-a_1\phi(\zeta)}\big)^{-1}$, with coefficients $a_0$ and $a_1$ and a feature $\phi(\zeta)$ of the score, models $\pi(\zeta)=P(d=1\,|\,\zeta)$. As $\pi$ depends on $\zeta$ alone, $\bar\psi_{\mathrm{J}}$ and $\bar\psi_{\mathrm{C}}$ denote $\psi_{\mathrm{J}}$ and $\psi_{\mathrm{C}}$ averaged over the positions of the pool's jammer and clutter detections. From Bayes' rule \cite{saerens_adjusting_2002}, the posterior odds of clutter are its prior odds times the likelihood ratio, $(1-\pi(\zeta))/\pi(\zeta) = [(1-\pi_0)/\pi_0]\,\bar\psi_{\mathrm{C}}(\zeta)/\bar\psi_{\mathrm{J}}(\zeta)$, where $\pi_0=P(d=1)$ is the fraction of jammer detections in the pool. The tracker uses
\begin{equation}
\bar\Lambda(\zeta) = \frac{\bar\psi_{\mathrm{C}}(\zeta)}{\bar\psi_{\mathrm{J}}(\zeta)} = \frac{1-\pi(\zeta)}{\pi(\zeta)}\cdot\frac{\pi_0}{1-\pi_0}
\label{eq:lambda}
\end{equation}
in place of $\Lambda(\mathbf{z}_m,\zeta_m)$. $\bar\Lambda(\zeta)$ equals $\Lambda(\mathbf{z},\zeta)$ only if neither score density depends on $\mathbf{z}$; Section~\ref{sec:experiments}-\ref{sec:exp-track} shows the effect of this approximation.

\section{SIMULATION AND DATASET GENERATION}
\label{sec:datasets}

\subsection{Simulator}
\label{sec:simulator}

The MATLAB ray tracer of our earlier urban studies
\cite{jaramillo-civill_bayesian_2026,gonzalez-gudino_active_2026} is too slow for tens of thousands of fields, so we built a GPU simulator on Sionna RT
\cite{hoydis_sionna_2023}, to be released, with the same settings. Building geometry comes from OpenStreetMap, and rays undergo specular reflection, diffraction, including edge diffraction, and refraction, with up to 80 interactions and $10^{7}$ rays per transmitter.

The region $\mathcal{A}$ is a $3\times3$~km area of Midtown Manhattan, New York City, covered by the grid of Section~\ref{sec:tad}-\ref{sec:detector}. Each jammer radiates 10~dBW at GPS L1 (1575.42~MHz) from an isotropic antenna 1.5~m above ground. For every jammer position $\mathbf{p}$, ray tracing gives $h(\mathbf{q}_{uv},\mathbf{p})$ at every cell center, from which
\eqref{eq:rss} yields the RSS of any set of jammers without further ray tracing. For the RSS field fit of Section~\ref{sec:tad}-\ref{sec:rfs}\ref{sec:interface}, we also ray trace one single-jammer map per street cell, 27\,788 in total, with the jammer at a random position within the cell. We set $P_{\mathrm{N}} = N_0B = 8\times10^{-15}$~W ($-140.97$~dBW), the thermal noise power for a noise density $N_0 = -204$~dBW/Hz
\cite{nardin_crowdsourced_2023} over a front-end bandwidth $B = 2$~MHz that covers the main lobe of the C/A signal, assuming that the jammer power falls within this band. We set $\sigma_\varepsilon = 1$~dB and draw $\varepsilon$ independently for every cell and field, since deterministic ray tracing would leave jammer-free fields flat.

\begin{figure*}[t]
\centering
\includegraphics[width=\textwidth,trim=18 9 7 6,clip]{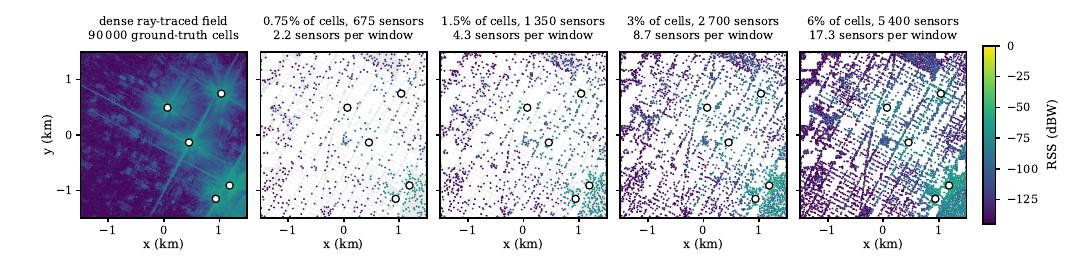}
\caption{Sensor-density ladder for one ray-traced snapshot with $K=5$ jammers (white circles) at identical positions in every panel. The window is the detector's $17\times17$-cell ($170\times170$~m) receptive field, set by its four stride-1 $5\times5$ convolutions. Most sensors observe little more than the noise floor, and jammers whose footprint no sensor samples lose their evidence as the density falls.}
\label{fig:ladder}
\end{figure*}

Since GNSS receivers operate outdoors, sensors are placed only on street cells, i.e., cells outside buildings, which make up 31\% of the cells. The layout $\mathcal{S}$ is drawn uniformly among these cells, and the sensors are then spread apart with the relocation step of DeepMTL. It contains $|\mathcal{S}| = \eta G^2$ sensors, where the density $\eta\in\{0.75, 1.5, 3, 6\}\%$ ranges from an early to a mature crowdsourced deployment (Fig.~\ref{fig:ladder}). The highest density is DeepMTL's default, above which accuracy saturates \cite{zhan_deepmtl_2021}.

\subsection{Snapshot Dataset}
\label{sec:snapshot}

The detector works on single scans, so it is trained on independent snapshots rather than on correlated trajectory frames. We ray trace 20\,000 jammer positions drawn uniformly within the street cells and split them at random into 14\,000, 3\,000 and 3\,000 for training, validation and test. A snapshot is a single scan, generated by \eqref{eq:rss} for $K$ positions from one split, with $K$ stratified over $\{0,\dots,10\}$ ($1/11\approx9\%$ jammer-free), $\eta$ drawn uniformly from the four densities, and new draws of $\varepsilon$ and $\mathcal{S}$. This yields 70\,000, 15\,000 and 15\,000 snapshots, the scale of DeepMTL. The detector is trained on the 70\,000 training snapshots, validation selects its hyperparameters and checkpoint, and the test split, used once, yields its detection metrics. No configuration repeats across splits, so the test measures generalization to unseen configurations within the city, not to a new city.

\subsection{Trajectory Dataset}
\label{sec:traj}
\label{sec:trajectory}

Tracking sequences are built from straight, constant-speed paths along street corridors,
\begin{equation}
\mathbf{p}_t = \mathbf{p}_0 + v\,t\,[\cos\theta,\ \sin\theta]^{\top},
\label{eq:traj}
\end{equation}
where $t = 0, 1, \dots, 59$~s, $\mathbf{p}_0\in\mathcal{A}_{\mathrm{o}}$ is the start position, $\theta\in[0,2\pi)$ the heading and $v\in\{3, 9, 15\}$~m/s the speed. Start and heading are rejection sampled so that the path avoids buildings and does not retrace an accepted one. We ray trace every frame of 102 paths, equally divided among the speeds, and split them into two disjoint pools of 51, so that no path seen in validation reappears in the test. Each pool yields 500 scenarios, generated in the same way as the snapshots except that $K$, $\eta$ and $\mathcal{S}$ are fixed within a scenario and $\varepsilon$ is redrawn at every frame. Frame $t$ evaluates \eqref{eq:rss} at the positions $\mathbf{p}_{t,k}$, $k=1,\dots,K$, of $K$ of the pool's paths. The tracker has no trained component apart from the logistic calibration of the detection scores (Section~\ref{sec:tad}-\ref{sec:rfs}\ref{sec:interface}), which is fitted on validation detections, so there is no training split. Validation selects the operating point of the whole system and the tracker's parameters, and the test split reports tracking performance. The detector never sees a trajectory frame, so its detections are out of sample, although from the city it was trained in.

\section{EXPERIMENTS}
\label{sec:experiments}
We first define the metrics and the selection protocol (Section~\ref{sec:experiments}-\ref{sec:exp-metrics}). We then evaluate the detector (Section~\ref{sec:experiments}-\ref{sec:exp-det}), compare it with the localization baseline MLMS \cite{liu_clustering_2020} (Section~\ref{sec:experiments}-\ref{sec:exp-det-baselines}), and evaluate the PMBM tracker on the detections of all three (Section~\ref{sec:experiments}-\ref{sec:exp-track}).

\subsection{Metrics and Joint Operating-Point Selection}
\label{sec:exp-metrics}
\emph{Detection metrics.} A detection and a ground-truth jammer are matched if they are closer than the matching radius $c = 100$~m, with the closest pairs taken first and each used at most once; unmatched jammers are missed and unmatched detections are false alarms. The miss rate MR is the fraction of jammers missed, the false-alarm rate FR the number of false alarms per jammer, and the localization error $L_{\mathrm{err}}$ the mean distance of the matched pairs. Varying the extractor threshold traces the receiver operating characteristic (ROC) of MR against FR.

\emph{Tracking metrics.} The tracker can be wrong both about the number of jammers and about their positions, so its accuracy is measured by a distance between sets, the GOSPA metric \cite{rahmathullah_generalized_2017}. At each scan, with order 2, $\alpha = 2$ and cutoff $c$,
\begin{equation}
\begin{split} d(\hat{\Xset}_t,\Xset_t)^2 = \min_{\gamma}\Big(&\sum_{(i,k)\in\gamma}
\|\hat{\mathbf{p}}_{t,i}-\mathbf{p}_{t,k}\|^2\\ &+ \frac{c^2}{2}\big(|\hat{\Xset}_t|+|\Xset_t|-2|\gamma|\big)\Big),
\end{split}
\label{eq:gospa}
\end{equation}
where $\hat{\mathbf{p}}_{t,i}$ and $\mathbf{p}_{t,k}$ are the $i$-th estimated and the $k$-th true jammer positions, and $\gamma$ is a set of pairs $(i,k)$ that uses each estimate and each jammer at most once. The first term is the localization error of the paired estimates. The second adds $c^2/2$ per missed jammer or false estimate, so a pair farther apart than $c$, which would cost more than $c^2$, is never assigned. To compare detections and tracks, we score them alike: GOSPA also takes the detections of a scan as the estimated set, and MR, FR and $L_{\mathrm{err}}$ take the positions in $\hat{\Xset}_t$ as detections, with the same matching.

The estimate $\hat{\Xset}_t$ takes, from the global hypothesis of highest weight, the means of the $\hat K_t$ Bernoulli components with the highest existence probabilities, where $\hat K_t$ is the posterior's most probable number of jammers.

\emph{Joint operating-point selection.} Every choice is made on validation data, and the selected configurations are tested once. The tracker bridges short gaps in the detections and discards false alarms that do not recur, so the threshold that minimizes MR at a fixed FR does not, in general, minimize GOSPA. We therefore select the detector's settings, the extractor $E$ and its threshold $\tau$, together with the tracker's, $\pd$ and the uniform clutter intensity $\lfa(\mathbf{z})=\bar\lambda/|\mathcal{A}|$. Since extraction and association are not differentiable, the selection is a search over the candidate values of Table~\ref{tab:tracker-params} for the combination with the lowest GOSPA averaged over the validation scans, with each threshold identified by its validation FR. Tracker configurations are compared by their GOSPA difference paired over the test scenarios, with a 95\% normal-approximation confidence interval.

\begin{table*}[t]
\caption{Detection on the snapshot test split: MR and $L_{\mathrm{err}}$ at
the four false-alarm rates, read from the ROC, for all snapshots and per
sensor density $\eta$ and number of jammers $K$.}
\label{tab:det-test}
\centering
\setlength{\tabcolsep}{4pt}
\begin{tabular}{@{}lcccccccccccccccc@{}}
\toprule
& \multicolumn{8}{c}{simplePeak} & \multicolumn{8}{c}{YOLOv3-cust} \\
\cmidrule(lr){2-9}\cmidrule(lr){10-17}
& \multicolumn{4}{c}{MR (\%) $\downarrow$ at FR} & \multicolumn{4}{c}{$L_{\mathrm{err}}$ (m) $\downarrow$ at FR}
& \multicolumn{4}{c}{MR (\%) $\downarrow$ at FR} & \multicolumn{4}{c}{$L_{\mathrm{err}}$ (m) $\downarrow$ at FR} \\
\cmidrule(lr){2-5}\cmidrule(lr){6-9}\cmidrule(lr){10-13}\cmidrule(lr){14-17}
Snapshots & 2\% & 5\% & 10\% & 25\% & 2\% & 5\% & 10\% & 25\% & 2\% & 5\% & 10\% & 25\% & 2\% & 5\% & 10\% & 25\% \\
\midrule
All & 32.8 & 21.3 & 17.3 & 16.0 & 16.0 & 19.1 & 20.4 & 20.9 & 17.5 & 11.4 & 8.6 & 6.1 & 15.4 & 16.4 & 16.6 & 16.4 \\
\midrule
$\eta=0.75\%$ & 60.2 & 38.9 & 31.2 & 28.5 & 24.9 & 30.6 & 32.8 & 33.6 & 32.3 & 21.1 & 15.8 & 11.3 & 22.2 & 23.7 & 23.8 & 23.1 \\
$\eta=1.5\%$ & 39.4 & 24.5 & 19.2 & 17.6 & 20.1 & 23.6 & 25.0 & 25.5 & 18.9 & 11.7 & 8.5 & 5.8 & 18.3 & 19.2 & 19.1 & 18.7 \\
$\eta=3\%$ & 20.8 & 13.4 & 11.1 & 10.4 & 14.7 & 16.0 & 16.6 & 16.8 & 11.5 & 7.7 & 6.0 & 4.4 & 13.7 & 14.2 & 14.3 & 14.3 \\
$\eta=6\%$ & 10.7 & 8.4 & 7.7 & 7.6 & 10.2 & 10.7 & 10.8 & 10.8 & 7.4 & 5.1 & 4.0 & 3.0 & 9.6 & 9.9 & 10.1 & 10.3 \\
\midrule
$K=1$--3 & 29.1 & 16.4 & 12.0 & 10.8 & 15.5 & 18.6 & 19.9 & 20.4 & 13.0 & 7.9 & 5.6 & 3.8 & 15.2 & 15.9 & 16.1 & 15.9 \\
$K=4$--7 & 32.0 & 20.2 & 16.1 & 14.7 & 16.0 & 19.1 & 20.4 & 20.9 & 16.7 & 10.6 & 8.0 & 5.6 & 15.4 & 16.4 & 16.5 & 16.3 \\
$K=8$--10 & 34.2 & 23.3 & 19.5 & 18.3 & 16.1 & 19.2 & 20.5 & 21.0 & 19.2 & 12.9 & 9.8 & 7.1 & 15.5 & 16.6 & 16.8 & 16.7 \\
\bottomrule
\end{tabular}
\end{table*}

\subsection{Detector Training, Validation and Performance}
\label{sec:exp-det}

The detector localizes the jammers of one scan and is the first stage of the tracker, so we train, validate and
test it on snapshots first.

\emph{Settings.} The cells are 10~m wide and $G = 300$, so that the grid covers
the $3\times3$~km area of Section~\ref{sec:datasets}-\ref{sec:simulator}.
sen2peak is the original stack of four $5\times5$ convolutions with 8, 32, 8
and 1 output channels, and its target amplitude is $A = 10$. YOLOv3-cust
upsamples the sen2peak heatmap $\hat{\mathbf{\Phi}}$ from 300 to 1248 pixels
per side, as DeepMTL does from 100 to 416, so that the blobs keep the size its
anchors were designed for. Its loss \eqref{eq:yolo} weights the empty boxes by
$\omega = 100$.

\emph{Training.} sen2peak is trained on the 70\,000 training snapshots as in
Section~\ref{sec:tad}-\ref{sec:detector}, with a learning rate of $10^{-3}$,
batches of 32 and 30 epochs. YOLOv3-cust is trained on the
sen2peak heatmaps of all 70\,000 of them, for 6 epochs with batches of 8, with
the original anchors of 15, 25 and 35~pixels and only its stride-8 head, since the
two coarser heads carry anchors designed for natural images, and with a cosine
decay of the learning rate from $10^{-4}$ to $10^{-6}$. simplePeak has no
trained parameters.

\emph{Validation.} Three hyperparameters are selected by the MR at FR $=5\%$
on the 15\,000 validation snapshots: the target width
$\sigma_{\mathrm{b}}\in\{9,18\}$~m of sen2peak (target windows of
$5\times5$ and $9\times9$ cells), jointly with the suppression radius
$\rho\in\{1,6,10,20,32\}$ cells of simplePeak, and the IoU threshold
$\theta_{\mathrm{NMS}}\in\{0.1,0.2,0.5\}$ of YOLOv3-cust. The selected values are $\sigma_{\mathrm{b}}=18$~m,
$\rho=20$ and $\theta_{\mathrm{NMS}}=0.1$, with an MR of 21.6\% for simplePeak
and 11.5\% for YOLOv3-cust at FR $=5\%$. With these values,
simplePeak merges jammers closer than 200~m, and YOLOv3-cust only those within a
few tens of meters.

\emph{Test.} Table~\ref{tab:det-test} reports the MR and $L_{\mathrm{err}}$ on
the test snapshots at the four false-alarm rates, per sensor density and number
of jammers. First, YOLOv3-cust misses fewer jammers than
simplePeak at every false-alarm rate, about half as many at FR $=5\%$, and
localizes them slightly better. Second, both extractors miss far fewer jammers as
the sensors become denser, since more jammers then have a sensor close enough to
sense them (Fig.~\ref{fig:ladder}), whereas performance degrades much less as the number of jammers grows. Third, allowing more false alarms lowers the threshold, which admits weaker
peaks that are localized less precisely, so $L_{\mathrm{err}}$ grows with FR,
mostly for simplePeak.
Fourth, on the jammer-free snapshots, neither extractor reports a jammer at the
threshold of FR $=5\%$, and YOLOv3-cust reports none even at FR $=25\%$. Both detectors are passed to the tracker, which selects the
extractor (Section~\ref{sec:experiments}-\ref{sec:exp-track}), since a better
detector on snapshots need not be better end to end.

\subsection{Comparison With a Multiple-Jammer Localization Baseline}
\label{sec:exp-det-baselines}

As argued in Section~\ref{sec:intro}, the localization baseline is multi-jammer
localization with mean shift (MLMS) \cite{liu_clustering_2020}, a crowdsourced
localizer that, unlike those of \cite{borio_jammer_2016,wang_efficient_2020},
handles multiple jammers and can run on our data with few changes. It clusters the sensors by a
mean shift weighted by the change of each sensor's jam-to-signal ratio (JSR)
when the jamming starts, and reports one jammer per cluster. Two of its parts
must be adapted to our setting, and Appendix~\ref{app:mlms} describes MLMS
together with these adaptations. First, MLMS needs the JSR of each sensor
before and after the jamming starts, whereas our sensors report a single RSS
reading. As the noise floor is known, we obtain the change of the JSR from the
noise rise, the rise of the RSS above the floor. Second, MLMS returns its
estimates without a confidence, so we score each by the largest noise rise among the sensors within the mean-shift radius of it. A threshold on this score trades misses for false alarms and traces
an ROC that can be compared with those of our detectors. The hyperparameters of
MLMS are selected on validation (Appendix~\ref{app:mlms}).
As MLMS assumes that jamming is present, it is compared with YOLOv3-cust, the
better of our two detectors, with the same matching and metrics on
all test snapshots with $K\ge1$.
Table~\ref{tab:det-baselines} reports the results.

First, MLMS misses more jammers than YOLOv3-cust at every false-alarm rate, more
than four times as many at FR $=5\%$. Second, MLMS also misses fewer jammers as the sensors become denser, but its gap to YOLOv3-cust is largest at the sparsest density, with an MR of 76.3\% against 21.1\% at FR $=5\%$, and its MR hardly changes with the number of jammers.
Third, MLMS finds most jammers only when many false alarms are allowed. Its
score, the largest noise rise near the estimate, can be as high for a
false cluster as for a true one, so lowering the threshold to reach most true
clusters also lets many false ones pass. YOLOv3-cust instead scores each
detection by a learned objectness that uses the whole blob of the heatmap, and
ranks most true detections above the false ones.

\begin{table}[t]
\caption{Comparison with the multiple-jammer baseline MLMS on the snapshot test
split with $K\ge1$: MR and $L_{\mathrm{err}}$ at the four false-alarm rates,
read from the ROC.}
\label{tab:det-baselines}
\centering
\setlength{\tabcolsep}{3pt}
\begin{tabular}{@{}lcccccccc@{}}
\toprule
& \multicolumn{4}{c}{MR (\%) $\downarrow$ at FR} & \multicolumn{4}{c}{$L_{\mathrm{err}}$ (m) $\downarrow$ at FR} \\
\cmidrule(lr){2-5}\cmidrule(lr){6-9}
Method & 2\% & 5\% & 10\% & 25\% & 2\% & 5\% & 10\% & 25\% \\
\midrule
MLMS \cite{liu_clustering_2020} & 90.5 & 52.7 & 24.2 & 15.3 & 4.4 & 16.1 & 24.4 & 26.5 \\
YOLOv3-cust (ours) & 17.5 & 11.4 & 8.6 & 6.1 & 15.4 & 16.4 & 16.6 & 16.4 \\
\bottomrule
\end{tabular}
\end{table}

\subsection{Tracking Validation and Performance}
\label{sec:exp-track}
The tracker runs on the 500 validation and 500 test trajectory scenarios of Section~\ref{sec:datasets}-\ref{sec:traj}, of 60 scans each.

\emph{Settings.} The scan period is $\Delta=1$~s, $\sigma_q=0.1$~m/s$^2$, as the jammers move at constant velocity, $\sigma_r=30$~m, and $p_{\mathrm{S}}=0.99$. $\lambda_{\mathrm{B}}$ is a $6\times6$ grid of Gaussians 500~m apart, with position and velocity standard deviations of 250~m and 7.25~m/s and a mass of 0.05 per scan, and the initial $\mu$ has the same shape and mass 5. The gates have probability 0.99, Murty's algorithm generates at most 50 global hypotheses per scan, and global hypotheses with weight below $10^{-4}$, Bernoulli components with existence probability below $10^{-3}$ and components of $\mu$ with weight below $10^{-6}$ are pruned. Table~\ref{tab:tracker-params} gives the candidate values of the joint operating-point selection.

\begin{table}[t]
\caption{Candidate values of the joint operating-point selection and the selected values.}
\label{tab:tracker-params}
\centering
\setlength{\tabcolsep}{3pt}
\begin{tabular}{@{}lll@{}}
\toprule
Parameter & Candidates & Selected \\
\midrule
Extractor $E$ & simplePeak, YOLOv3-cust & YOLOv3-cust \\
Threshold (FR on validation) & 2, 5, 10, 25\% & 5\% \\
\quad with detector confidence & 2, 5, 10, 25\% & 5\% \\
\quad with RSS field fit & 2, 5, 10, 25\% & 10\% \\
Detection probability $\pd$ & 0.7, 0.8, 0.9 & 0.7 \\
Clutter per scan $\bar\lambda$ & 3, 10, 30 & 10 \\
\bottomrule
\end{tabular}
\end{table}

\begin{figure}[t]
\centering
\includegraphics[width=\columnwidth]{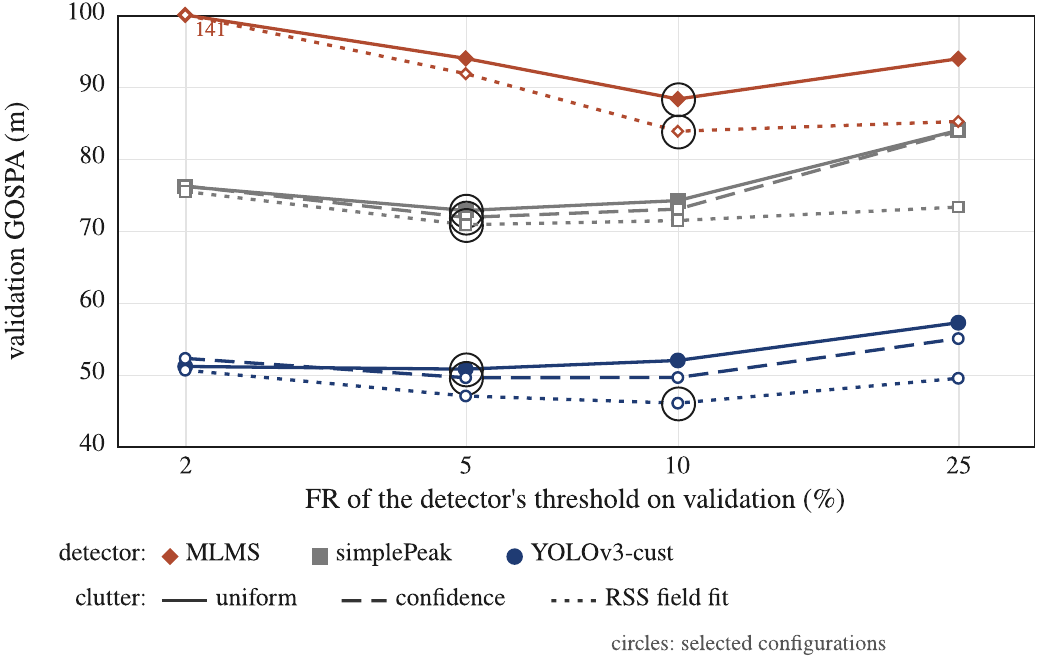}
\caption{Validation GOSPA against the FR of the detector's threshold, with one color per detector and one line style per clutter intensity. Circles mark the selected configurations.}
\label{fig:val-gospa}
\end{figure}

\emph{Joint operating-point selection.} Fig.~\ref{fig:val-gospa} shows the validation GOSPA of the best $(\pd,\bar\lambda)$ at each threshold. GOSPA depends more on the threshold than on $\pd$ and $\bar\lambda$, YOLOv3-cust is better than simplePeak at all 36 settings, and the selected configuration is YOLOv3-cust at FR $=5\%$, with $\pd=0.7$ and $\bar\lambda=10$, at a validation GOSPA of 50.75~m. We let the tracker expect more false alarms per scan, $\bar\lambda$, than the detectors produce, at most 1.22, so that a false alarm repeating at one place is not tracked as a stationary jammer.

\begin{figure*}[t]
\centering
\includegraphics[width=\textwidth]{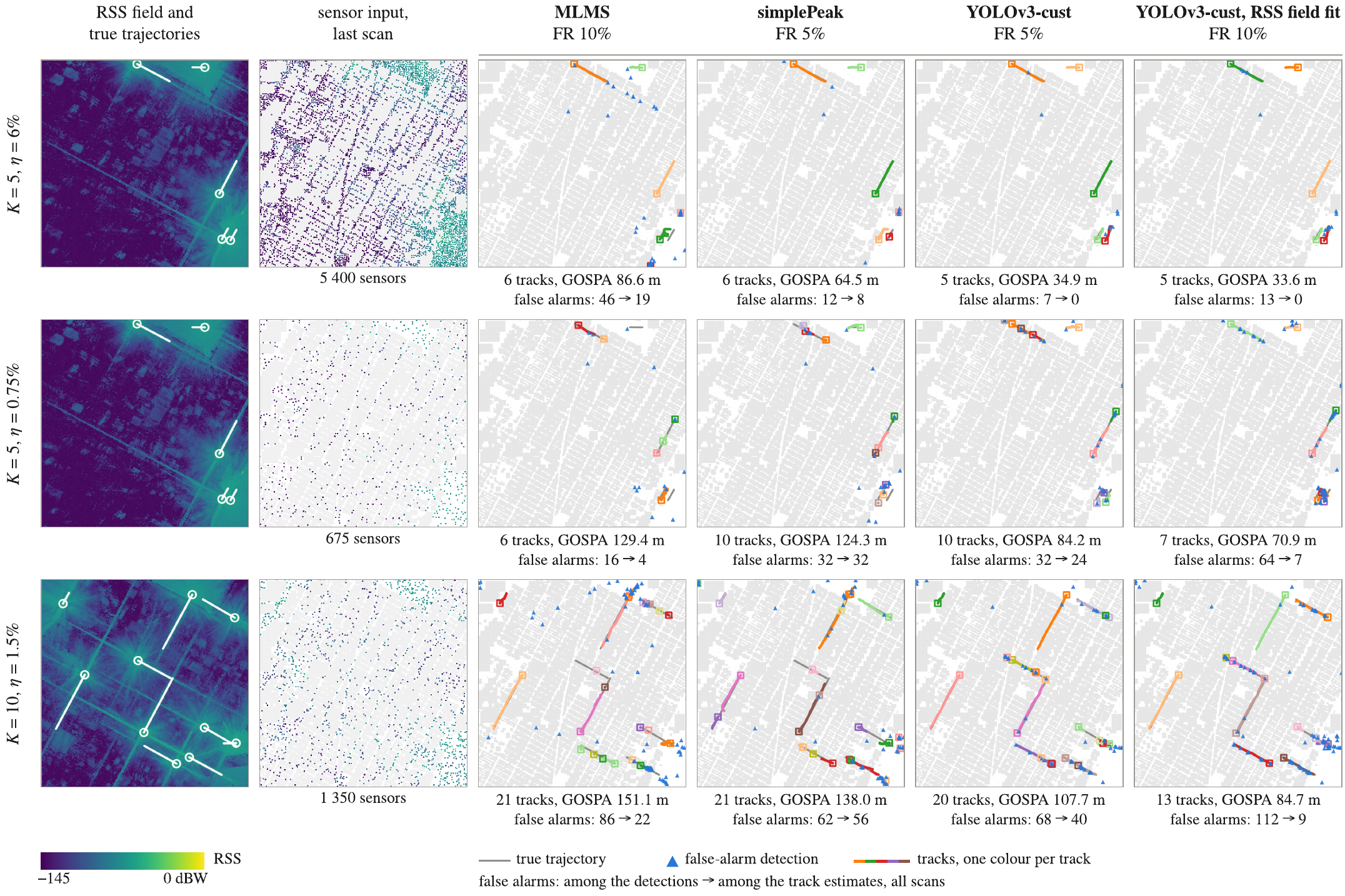}
\caption{Three test scenarios: $K=5$ jammers at $\eta=6\%$, the same scenario with its sensors redrawn at $\eta=0.75\%$, and $K=10$ at $\eta=1.5\%$. From left: the true RSS field and trajectories, the sensor input, and the detections of all scans and the PMBM tracks of MLMS, simplePeak and YOLOv3-cust with uniform clutter and of YOLOv3-cust with the RSS field fit, each at its selected threshold. Below each panel: tracks, GOSPA and false alarms.}
\label{fig:qual}
\end{figure*}

\emph{Detector confidence and RSS field fit.} We compare two scores. The detector confidence $\zeta_m^{\mathrm{conf}}$ is the value each detector already thresholds: the heatmap value of the simplePeak peak and the objectness $\hat o_m$ of the YOLOv3-cust box centered at $\mathbf{z}_m$ (Section~\ref{sec:tad}-\ref{sec:detector}\ref{sec:extraction}). The RSS field fit $\zeta_m^{\mathrm{fit}}$ applies to any detector since it only needs the detection position and the sparse RSS field: it tests whether a jammer near $\mathbf{z}_m$ explains the sensed RSS of the nearby sensors better than the other detections of the scan alone. To avoid ray tracing at run time, each detection is assigned the single-jammer map of the street cell it lies in, ray traced in advance (Section~\ref{sec:datasets}-\ref{sec:simulator}), where $h_{\mathbf{q}}(\cdot)$ denotes the map of the street cell with center $\mathbf{q}$. The test uses the RSS at the sensors $\mathcal{V}_m$ within 400~m of $\mathbf{z}_m$. Without a jammer near $\mathbf{z}_m$, sensor $n$ senses the noise and the power of the other detections. With a jammer in a street cell $\mathbf{q}$ of $\mathcal{Q}_m$, the cells within 20~m of $\mathbf{z}_m$, it also sees $h_{\mathbf{q}}(\mathbf{s}_{t,n})$. Under the measurement model in \eqref{eq:rss}, $\zeta_m^{\mathrm{fit}}$ is computed from $\kappa_m$, the generalized log-likelihood ratio of the second case against the first, at the best-fitting $\mathbf{q}$:
\begin{equation}
\begin{split}
\kappa_m &= \max_{\mathbf{q}\in\mathcal{Q}_m}\ \frac{1}{2\sigma_\varepsilon^2}\sum_{n\in\mathcal{V}_m}\Big(\hat\varepsilon_{0,n}^2-\hat\varepsilon_{1,n}(\mathbf{q})^2\Big),\\
\hat\varepsilon_{0,n} &= y_{t,n}-10\log_{10}(P_{\mathrm{N}}+b_{m,n}),\\
\hat\varepsilon_{1,n}(\mathbf{q}) &= y_{t,n}-10\log_{10}\big(P_{\mathrm{N}}+b_{m,n}+h_{\mathbf{q}}(\mathbf{s}_{t,n})\big),
\end{split}
\label{eq:llr}
\end{equation}
where $b_{m,n}$ is the power that the maps of the other detections predict at sensor $n$, and $\hat\varepsilon_{0,n}$, $\hat\varepsilon_{1,n}(\mathbf{q})$ are the residuals of the two cases. For a false alarm, $\kappa_m\le 0$ is expected. The RSS field fit is the signed logarithm $\zeta_m^{\mathrm{fit}}=\operatorname{sign}(\kappa_m)\log(1+|\kappa_m|)$, which compresses its range, and the classifier takes $\zeta$ itself, or its logit for the YOLOv3-cust confidence.

\emph{Per-detection clutter intensity.} The score replaces the uniform clutter intensity with $\lambda_{\mathrm{C},m}=\bar\lambda\,\bar\Lambda(\zeta_m)/|\mathcal{A}|$, favoring the global hypotheses that assign likely false alarms to clutter and likely jammers to tracks. The update of Section~\ref{sec:tad}-\ref{sec:rfs}\ref{sec:interface} treats each score, given its origin, as independent of the other detections and of the detection's position. Our scores approximate this, since nearby detections share sensors and network features, the RSS field fit is computed given the other detections, and the score varies with the local sensor density, so the filter computes an approximation of the posterior. Since a score lets the tracker afford a looser threshold, we fix $\pd$ and $\bar\lambda$ and select the threshold again, and validation GOSPA for YOLOv3-cust falls from 50.75~m to 49.56~m with the confidence and to 46.02~m with the field fit (Fig.~\ref{fig:val-gospa}).

The test results (Table~\ref{tab:track-test}) confirm the validation ones. For YOLOv3-cust, tracking alone lowers GOSPA from 62.42~m for the detections to 52.99~m and reports no jammer in any of the 46 jammer-free scenarios. Scoring each detection lowers it further, to 51.33~m with the detector confidence and to 47.98~m with the RSS field fit, with smaller gains on simplePeak, all significant at 95\%. The RSS field fit helps most where tracking is hardest: its gain grows with the number of jammers for every detector, for YOLOv3-cust from 3.37~m with one to three jammers to 7.27~m with eight to ten. It also helps MLMS, from 91.98 to 85.78~m, yet the detector matters more than the clutter model: YOLOv3-cust with uniform clutter is already at 52.99~m.

The RSS field fit costs 10.8~ms per scan on one CPU core and a 10~GB library of single-jammer maps, and since these maps come from the simulator that generated the data, its results are optimistic. To test its robustness, we add an independent 8~dB error to every map value: test GOSPA rises by 1.26~m and still remains 3.75~m below uniform clutter. Any other per-detection score, such as the detector confidence, can replace it where no maps exist.

\begin{table}[t]
\caption{Test results over the 500 test scenarios, per scan. ``vs uniform'' is the mean difference from the uniform-clutter tracks of the same detector, with its 95\% confidence interval. Each tracker uses its threshold of Table~\ref{tab:tracker-params}, and each Det.\ row the threshold of the uniform tracker.}
\label{tab:track-test}
\centering
\setlength{\tabcolsep}{1.6pt}
\begin{tabular}{@{}ll c c ccc@{}}
\toprule
 & & GOSPA & vs uniform & MR & FR & $L_{\mathrm{err}}$ \\
 & & (m) & (m) & (\%) & (\%) & (m) \\
\midrule
\multicolumn{7}{@{}l}{\emph{MLMS}}\\
Det. & & 102.84 & $+10.86$ {\scriptsize$[+9.83,+11.89]$} & 24.5 & 14.2 & 26.1 \\
Tracks & Uniform & 91.98 & -- & 25.6 & 6.2 & 24.1 \\
Tracks & RSS fit & 85.78 & $-6.20$ {\scriptsize$[-6.96,-5.44]$} & 22.9 & 3.2 & 24.3 \\
\midrule
\multicolumn{7}{@{}l}{\emph{simplePeak}}\\
Det. & & 84.58 & $+8.41$ {\scriptsize$[+7.78,+9.04]$} & 23.8 & 6.5 & 19.6 \\
Tracks & Uniform & 76.17 & -- & 19.3 & 5.1 & 19.0 \\
Tracks & Confidence & 74.59 & $-1.58$ {\scriptsize$[-1.80,-1.36]$} & 19.7 & 4.1 & 18.6 \\
Tracks & RSS fit & 73.58 & $-2.59$ {\scriptsize$[-2.92,-2.26]$} & 19.0 & 3.3 & 19.0 \\
\midrule
\multicolumn{7}{@{}l}{\emph{YOLOv3-cust (ours)}}\\
Det. & & 62.42 & $+9.43$ {\scriptsize$[+8.74,+10.12]$} & 9.4 & 6.0 & 16.4 \\
Tracks & Uniform & 52.99 & -- & 7.8 & 3.2 & 15.3 \\
Tracks & Confidence & 51.33 & $-1.66$ {\scriptsize$[-1.97,-1.36]$} & 8.0 & 1.9 & 15.1 \\
Tracks & RSS fit & 47.98 & $-5.01$ {\scriptsize$[-5.53,-4.49]$} & 5.3 & 2.1 & 15.4 \\
\bottomrule
\end{tabular}
\end{table}

A detector threshold can only trade misses for false alarms, but tracking lowers both at once: for YOLOv3-cust with uniform clutter, MR falls from 9.4 to 7.8\% and FR from 6.0 to 3.2\%. The RSS field fit goes further because it lets the tracker accept a looser threshold. More false alarms then reach the tracker, but the score explains them as clutter, so the tracks end with fewer false estimates than with uniform clutter, 2.1\% against 3.2\%, and fewer misses, 5.3\% against 7.8\%.

Fig.~\ref{fig:qual} shows this on two test scenarios and on the first of them with its sensors redrawn at $\eta=0.75\%$. YOLOv3-cust has the lowest GOSPA in every row, and adding the RSS field fit lowers it further, most with ten jammers. In that row, its looser threshold passes more false alarms to the tracker than uniform clutter does, yet far fewer of them become false track estimates. The first two rows differ only in the sensors: the RSS field fit lowers GOSPA by 1.3~m at 6\% but by 13.3~m at 0.75\%, where its looser threshold passes twice as many false alarms, 64 against 32, yet only 7 of them become false track estimates, against 24, and fewer jammers are missed.

\section{CONCLUSION}
\label{sec:discussion}
We localized and tracked multiple GNSS jammers in a city from sparse crowdsourced RSS. A detector built on YOLOv3 turns each scan into jammer detections, and a PMBM filter turns the detections into tracks, with the two selected jointly on validation and connected by a per-detection clutter intensity. On ray-traced Manhattan trajectories, the detector lowers the GOSPA of the MLMS baseline by 40\%, tracking lowers both the miss and false-alarm rates, which no detector threshold can do, and the RSS field fit score lowers test GOSPA further, from 52.99~m to 47.98~m. The gain grows with the number of jammers, holds for every detector, including the MLMS baseline, and persists when adding 8~dB errors to the propagation maps. Even so, the largest gain comes from the detector: YOLOv3-cust with uniform clutter outperforms MLMS with the RSS field fit.

This study has limitations that point to future work. The RSS field fit relies on a 10~GB library of maps from the simulator that generated the data, which makes its gain optimistic. A neural network that approximates ray tracing, such as PMNet \cite{lee2023pmnet_challenge}, winner of the ICASSP 2023 pathloss radio map prediction challenge \cite{yapar2023challenge}, could replace this library with a forward pass. Moreover, the evaluation used one simulated city, so other cities and real data would test how far the results generalize.

\penalty0
\appendix[The MLMS Baseline and Its Adaptation]
\label{app:mlms}

Multi-jammer localization with mean shift (MLMS) \cite{liu_clustering_2020}
estimates the positions of an unknown number of jammers from the positions of
the sensors and the change of each sensor's jam-to-signal ratio (JSR) when
the jamming starts. It assumes that jamming is present and has been detected,
that the jammers transmit simultaneously and persistently, and that each
sensor reports its JSR before and after the jamming starts. Our snapshots with
at least one jammer, $K\ge1$, on which we evaluate MLMS, meet the first two
assumptions but not the third, since our sensors report a single RSS reading
\eqref{eq:rss}. Moreover, MLMS returns its estimates without a confidence,
which an ROC requires. We therefore keep the method and adapt two of its parts:
its input, which we derive from the RSS, and a score for each estimate.

\emph{Adaptation 1: the JSR change from the noise floor.} The JSR of sensor
$n$ is the ratio of its noise and interference power to the power
$P_{\mathrm{S},n}$ of the satellite signals it receives. If $P_{\mathrm{S},n}$
does not change when the jamming starts, the JSR is
$P_{\mathrm{N}}/P_{\mathrm{S},n}$ before and
$(P_{\mathrm{N}}+J_n)/P_{\mathrm{S},n}$ after, in linear units, where
$J_n=\sum_{k}h(\mathbf{s}_n,\mathbf{p}_k)$ is the total jammer power at the
sensor. In dB, the change is the difference of the two, in which the
satellite power cancels,
\begin{equation}
\Delta\mathrm{JSR}_n = 10\log_{10}\Big(1+\frac{J_n}{P_{\mathrm{N}}}\Big),
\label{eq:jsr-rise}
\end{equation}
which is the rise of the in-band power above the noise floor, or noise rise. It
approaches the jammer-to-noise ratio $J_n/P_{\mathrm{N}}$, in dB, when the
jammer is well above the floor, and tends to 0~dB for a weak one. MLMS obtains
this rise from two readings, before and after the jamming starts. As the noise
floor $\bar P_{\mathrm{N}}$ in dBW is known, we obtain it from a single reading
instead. By \eqref{eq:rss},
subtracting the noise floor from the RSS gives the change of the JSR plus the
measurement error, and MLMS uses the noise rise
\begin{equation}
v_n = \big|\,y_n-\bar P_{\mathrm{N}}\big|
= \big|\,\Delta\mathrm{JSR}_n+\varepsilon_n\big|.
\label{eq:noise-rise}
\end{equation}

\emph{Adaptation 2: a score for each estimate.} We score each jammer estimate
of MLMS by the largest noise rise among the sensors within the mean-shift
radius $r_{\mathrm{ms}}$ of it. The estimates whose score exceeds a threshold
are reported. Sweeping this threshold trades misses for false alarms and gives
the ROC that Section~\ref{sec:experiments}-\ref{sec:exp-det-baselines} compares
with those of our detectors.

MLMS proceeds in three steps. First, each sensor $n$ whose noise rise reaches a lower cut $v_{\min}$, which we add to discard the sensors that read little more than noise, gets the weight $w_n=e^{v_n}/\sum_{n'}e^{v_{n'}}$, the softmax of $v_n$, and only these sensors take part in the next steps. Second, a run starts at a randomly drawn sensor and repeatedly moves its estimate $\hat{\mathbf{p}}$ of a jammer position to the weighted centroid
\begin{equation}
\mathbf{m}(\hat{\mathbf{p}}) = \frac{\sum_{n\in\mathcal{V}(\hat{\mathbf{p}})}w_n\,\mathbf{s}_n}{\sum_{n\in\mathcal{V}(\hat{\mathbf{p}})}w_n}
\label{eq:ms-centroid}
\end{equation}
of the set $\mathcal{V}(\hat{\mathbf{p}})$ of sensors within a radius $r_{\mathrm{ms}}$ of it, until $\hat{\mathbf{p}}$ stops moving. Third, the sensors that come within $r_{\mathrm{ms}}$ of $\hat{\mathbf{p}}$ during a run are marked as visited, and the next run starts from a sensor not yet visited, until all have been visited. When a run ends within $r_{\mathrm{ms}}$ of an earlier estimate, the two are merged into their midpoint, which keeps the larger of their two scores. Each remaining estimate is one jammer.

In open sky, the weights decrease with the distance to the jammer: a closer sensor
receives more jammer power $J_n$, so it has a larger $v_n$, which the
exponential turns into a much larger weight. Since
$v_n\approx\Delta\mathrm{JSR}_n$,
\begin{equation}
w_n\propto e^{v_n}\approx\Big(1+\frac{J_n}{P_{\mathrm{N}}}\Big)^{10/\ln10}.
\label{eq:mlms-weight}
\end{equation}
For one strong jammer in free space, the jammer power falls with the square of
the distance $d_n$ to the jammer, $J_n\propto d_n^{-2}$, so the weight falls
approximately as $d_n^{-8.7}$. The
sensors closest to a jammer thus dominate its centroid, as in the weighted
centroid of \cite{wang_efficient_2020}. MLMS was evaluated with ray tracing over
terrain without buildings \cite{liu_clustering_2020}, whereas in a city $h$ is
shaped by the buildings, and the strongest sensor near a jammer need not be
the closest.

The radius and the cut are hyperparameters selected jointly on the
validation snapshots with $K\ge1$, by the MR at FR $=5\%$, over radii from 50 to
500~m and cuts from 0 to 30~dB. The selected values, $r_{\mathrm{ms}}=200$~m and
$v_{\min}=10$~dB, are used for all densities. Each run stops when
the jammer estimate moves less than $10^{-6}$~m, or after 100 iterations.

\section*{Acknowledgment}
The authors used Claude (Anthropic) to edit the wording of the text and to help write the code for the experiments and figures. The authors reviewed and verified all content and results.

\bibliographystyle{IEEEtran}
\bibliography{references}

\end{document}